\documentclass{nowsembleams}
\usepackage[T1]{fontenc}
\usepackage{courier}
\usepackage[utf8]{inputenc}
\usepackage[letterpaper,margin=1in]{geometry}
\usepackage[hidelinks]{hyperref}
\hypersetup{pdftitle={Nowsemble: Multimodal precipitation ensemble nowcasting with autocorrelated noise},pdfauthor={Ophélia Miralles, Håvard Homleid Haugen, Máté Mile, Christoffer Artturi Elo, Ivar Seierstad and Thomas Nipen}}
\AtBeginDocument{\nolinenumbers\let\internallinenumbers\relax}
\renewcommand{\aff}[1]{}
\renewcommand{\correspondingauthor}[1]{\gdef\preprintcontact{#1}}
\renewcommand{\abstract}[1]{\gdef\preprintabstract{#1}}
\renewcommand{\maketitle}{%
  \thispagestyle{headings}
  \vspace*{10pt}
  \begin{center}
    {\fontsize{18}{21}\selectfont\bfseries \thetitle\par}
    \vspace{19pt}
    {\normalsize\theauthors\par}
    \vspace{8pt}
    {\itshape\theaffiliation\par}
    \vspace{5pt}
    {\fontsize{10.5}{13}\selectfont Corresponding author: \preprintcontact\par}
  \end{center}
  \vspace{21pt}
  {\large\bfseries Abstract\par}\vspace{7pt}
  \noindent\preprintabstract\par}
\def\statement{\par\vspace{21pt}{\large\bfseries Significance statement\par}\vspace{7pt}\noindent}
\graphicspath{{figures/}}
\usepackage{booktabs}
\usepackage{array}
\usepackage{anyfontsize}
\makeatletter
\renewcommand{\p@subsection}{\thesection}
\makeatother
\usepackage{placeins}
\usepackage{tikz}
\usetikzlibrary{arrows.meta,positioning,calc}
\newcommand{\mmh}{\ensuremath{\mathrm{mm}\,\mathrm{h}^{-1}}}

\title{Nowsemble: Multimodal precipitation ensemble\\nowcasting with autocorrelated noise\\[0.35em]
{\large\mdseries A follow-up study to \textit{Pointwise is Pointless?}}}
\authors{Oph{\'e}lia Miralles\aff{a}\correspondingauthor{Oph{\'e}lia Miralles, Ophelia.miralles@met.no}, H{\aa}vard Homleid Haugen\aff{a}, M{\'a}t{\'e} Mile\aff{a},\\[2pt]Christoffer Artturi Elo\aff{a}, Ivar~Seierstad\aff{a}, and Thomas Nipen\aff{a}}
\affiliation{\aff{a}{Norwegian Meteorological Institute, Oslo, Norway}}

\abstract{We present Nowsemble, a multimodal graph neural network for precipitation nowcasting that generates two-hour scenarios at five-minute intervals over the Nordic radar domain. The model uses raw radar and station observations as separate inputs and a station-adjusted radar archive as its precipitation target. It combines these observations with recent lightning strike counts and the latest available analysis from the MetCoOp Ensemble Prediction System (MEPS). Nowsemble extends our multimodal nowcasting study by carrying stochastic state through successive forecast calls. Each member retains a spatially shared processor perturbation, while a correlated decoder state and the absolute lead time allow its precipitation field to evolve. A temporal loss matches observed changes across forecast blocks. The resulting members retain organised rain areas while developing different extents and intensities through the two-hour forecast. Local cases show Nowsemble capturing wet and dry areas missed by operational radar advection. At a lead time of 30 minutes, the mean fractions skill score of individual members exceeds that of radar advection at all three rain-rate thresholds (0.1, 0.5 and 1~\mmh) and all three neighbourhood sizes. In $5\times5$-cell neighbourhoods, this advantage persists to 115 minutes at all three thresholds. Ensemble spread increases with lead time, although the forecasts remain underdispersed.}

\begin{document}
\lefthyphenmin=3\relax\righthyphenmin=3\relax
\begingroup
\setstretch{1.18}
\maketitle
\statement
Accurate rainfall forecasts for the next few hours support flash-flood warnings and urban water management, where errors in storm location and timing can change the action required. A single forecast gives users little information about alternative outcomes. Deep learning is entering operational nowcasting, but weather services still need methods that combine their available observations and produce realistic, evolving rainfall scenarios. Nowsemble produces such scenarios with a graph-based model that connects observations at different locations and resolutions. The architecture can be adapted to regional observing networks, giving weather services a way to combine local measurements with ensemble prediction.

\endgroup
\clearpage
\section{Introduction}

Accurate precipitation forecasts for the next few hours support flash-flood warnings, urban water management, and decisions that depend on when and where rain will occur. For these applications, an ensemble should describe plausible rainfall evolutions that can be followed through time. Spatial extent, movement, and persistence determine how precipitation accumulates over a catchment, while alternative scenarios help users anticipate uncertainty. Radar extrapolation provides a strong baseline at short lead times, and stochastic schemes already represent uncertainty in its evolution \citep{spectral2013}. Learning from additional observations offers a way to anticipate growth and decay, provided that the resulting forecasts retain realistic rainfall structure and temporal continuity.

Combining heterogeneous observations and representing their forecast uncertainty are closely connected challenges. MetNet-3 and Global MetNet demonstrate the value of learning dense precipitation predictions from observations with different coverage and resolution \citep{andrychowicz2023deep,Agrawal2025}. Their grid-based architectures predict precipitation probability distributions at individual locations and lead times. These distributions describe local uncertainty, but do not by themselves define how rainfall varies jointly across space and time within an ensemble member. Producing complete scenarios requires this dependence to be represented explicitly. The treatment of the inputs also matters: sparse stations and dense radar fields have different spatial supports. A graph neural network (GNN) can connect these sources through separate encoders while retaining their observation locations, providing a flexible basis for combining regional observing networks.

Generative nowcasting has shown that detailed alternative rainfall evolutions can be learned from observed sequences \citep{ravuri2021skilful,leinonen_latent_2023,franchgpt2025,Wang2026}. At larger weather scales, graph-based generation and shared stochastic conditioning provide further approaches to ensemble prediction \citep{price2024gencast,Alet2025,Weyn2026}. For a multimodal nowcaster, the remaining task is to bring observation fusion and ensemble generation together at a cadence where individual rain systems must evolve continuously. A probabilistic objective evaluated separately at each location and lead time does not directly constrain time continuity or the spatial organisation of member differences. Reports of mesh-related precipitation artifacts and discontinuities between forecast blocks illustrate why these properties require explicit attention \citep{Rasp2026}.

Our earlier study, \textit{Pointwise is Pointless?}, examined how observation sources and training objectives affect Nordic precipitation nowcasts \citep{miralles2026pointwise}. Station inputs improved local verification without consistently improving the surrounding radar field, and configurations trained with the continuous ranked probability score (CRPS) gave more consistent radar-grid gains. During development, following individual members revealed further difficulties: independently perturbing hidden graph nodes produced visible spatial noise, and successive 30-minute forecast blocks could meet with an abrupt change. These findings motivated a construction in which sparse observations inform the precipitation field and stochastic conditioning persists through the forecast.

Here we present Nowsemble, a multimodal GNN producing five-minute precipitation ensemble members over two hours. Raw radar and Netatmo observations enter through separate encoders and are combined by the network, while station-adjusted radar provides the precipitation target. A spatially shared processor perturbation remains fixed for each member, while a separate, temporally correlated decoder state introduces new variation as the forecast advances. Conditioning on absolute lead time allows the decoder to adapt its response over the forecast horizon, and a loss on observed rainfall increments connects successive forecast blocks while allowing movement, growth, and decay. Together, these choices produce distinct, spatially organised precipitation trajectories. We evaluate their skill against the operational advection benchmark and examine their evolution in cases where the benchmark misses observed rain or incorrectly extends rain into a dry area. These cases complement the aggregate scores by showing how the combined observation and stochastic design change the forecasts available to users.

Section~\ref{sec:model} describes the inputs, radar processing, stochastic construction, and training objective. Section~\ref{sec:verif} introduces the test set and verification, followed by the results in Section~\ref{sec:results}. Section~\ref{sec:production} describes the forecast cycle at MET Norway. Section~\ref{sec:discussion} discusses the implications for multimodal ensemble nowcasting and the remaining limitations.

\section{Model and stochastic construction}
\label{sec:model}
\subsection{Multimodal graph architecture}
\label{sec:graph}

Nowsemble predicts 24 five-minute rain-rate fields on approximately 3.6 million Nordic radar points at 1-km spacing. Each call produces six fields, and four calls cover two hours. Four graph-transformer encoders ingest raw radar, Netatmo stations, recent lightning strike counts, and the latest available analysis from the MetCoOp Ensemble Prediction System (MEPS). The radar encoder receives ten fields spanning the preceding 45 minutes; the station and lightning encoders each receive five fields spanning the preceding 20 minutes. Each source remains on its native support before being mapped to a common triangular mesh of approximately 198,000 nodes at 8-km spacing. Gridded sources connect to their nearest mesh nodes, while the sparse station network uses two-neighbour connections. The encoded features are summed before a processor with 12 graph-transformer layers, 256 channels, and eight attention heads exchanges information across the mesh \citep{miralles2026pointwise}.

\begin{figure}[!htbp]
\centering
\resizebox{\linewidth}{!}{% The raw histories branch before either postprocessing head.
\begingroup
\definecolor{ink}{HTML}{182F44}
\definecolor{lineblue}{HTML}{416076}
\definecolor{teal}{HTML}{006E71}
\definecolor{rust}{HTML}{9E4D2E}
\begin{tikzpicture}[x=1cm,y=1cm,text=ink,
 font=\sffamily\fontsize{9.6}{11.5}\selectfont,
 block/.style={draw=lineblue,rounded corners=2pt,fill=lineblue!4,line width=.65pt,inner sep=4.6pt,align=center},
 learned/.style={block,draw=teal,fill=teal!6},
 head/.style={block,draw=rust,fill=rust!5},
 flow/.style={-{Stealth[length=5pt,width=4pt]},line width=.85pt,draw=lineblue},
 carry/.style={flow,dashed,draw=teal},
 tag/.style={font=\sffamily\bfseries\fontsize{9}{10.5}\selectfont,anchor=west}]
\node[tag,text=teal] at (0,4.12) {NEURAL FORECAST\quad / \quad FOUR CALLS};
\node[tag,text=rust] at (13.3,4.12) {AFTER THE ROLLOUT};
\draw[lineblue!45] (0,3.78) -- (12.72,3.78);
\draw[rust!55] (13.35,3.78) -- (17.76,3.78);
\draw[lineblue!45,densely dashed] (13.05,3.78) -- (13.05,-3.12);
\node[block,font=\sffamily\fontsize{8.6}{10.2}\selectfont,text width=2.32cm,minimum height=2.6cm] (in) at (0.91,0)
 {\textbf{Input histories}\\[3pt]Radar (45 min)\\Netatmo (20 min)\\Lightning (20 min)\\[4pt]\textbf{Latest MEPS}\\\textbf{analysis}};
\node[learned,text width=1.90cm,minimum height=1.50cm] (enc) at (4.00,0)
 {\textbf{Four source}\\\textbf{encoders}\\[2pt]Sum on mesh};
\node[learned,text width=2.03cm,minimum height=1.50cm] (pr) at (7.10,0)
 {\textbf{Processor}\\[2pt]12 layers\\8-km mesh};
\node[block,text width=3.80cm,minimum height=1.12cm] (qn) at (6.20,2.78)
 {\textbf{Member perturbation}\\Shared over the mesh\\Fixed across calls};
\node[block,text width=3.73cm,minimum height=1.12cm] (zn) at (10.62,2.78)
 {\textbf{Decoder conditioning}\\Correlated noise and\\absolute lead time};
\node[learned,text width=2.83cm,minimum height=1.42cm] (rain) at (10.62,1)
 {\textbf{Rain decoder}\\Latest field plus\\six residuals};
\node[learned,text width=2.83cm,minimum height=1.42cm] (li) at (10.62,-1)
 {\textbf{Lightning decoder}\\Six activity fields};
\node[head,text width=3.87cm,minimum height=1.56cm] (rh) at (15.55,1)
 {\textbf{Rain motion head}\\Common drift correction\\and local radar detail};
\node[head,text width=3.87cm,minimum height=1.56cm] (lh) at (15.55,-1)
 {\textbf{Optional lightning score}\\Blend with recent strikes\\advected by radar motion};
\node[text=rust,align=center] (obs) at (15.55,2.78)
 {\textbf{Recent observations}\\Radar and lightning};
\draw[flow] (in) -- (enc);
\draw[flow] (enc) -- (pr);
\draw[flow] (qn.south -| pr.north) -- (pr.north);
\draw[flow] (zn.south) -- (rain.north);
\draw[flow] (pr.east) -- (8.64,0) |- (rain.west);
\draw[flow] (8.64,0) |- (li.west);
\draw[flow] (rain.east) -- (rh.west);
\draw[flow] (li.east) -- (lh.west);
\draw[flow,draw=rust] (obs.south) -- (rh.north);
\draw[flow,draw=rust] (obs.east) -- (18.07,2.78) |- (lh.east);
\draw[carry] (12.65,1) -- (12.65,-2.68) -| (enc.south);
\fill[teal] (12.65,1) circle(1.6pt);
\fill[teal] (12.65,-1) circle(1.6pt);
\node[fill=white,inner sep=3pt,align=center,text=teal] at (8.32,-2.68)
 {\textbf{Update histories with neural outputs}\\Six five-minute fields per call};
\node[align=center,text=rust] at (15.55,-2.68)
 {\textbf{Rain to +120 min}\\\textbf{Member score to +30 min}};
\end{tikzpicture}
\endgroup}
\caption{Nowsemble architecture. Source-specific encoders contribute to a common hidden mesh. A member retains its processor-noise vector across the four model calls. The precipitation decoder also receives an evolving noise state and features encoding the absolute lead time. Predicted precipitation and lightning update the histories used by the next call. The latest radar field supplies the precipitation persistence reference. After the last call, a motion head adjusts precipitation. An optional second head produces five-minute lightning scores for individual members. We derive ensemble lightning probabilities separately from the decoder output.}
\label{fig:architecture}
\end{figure}
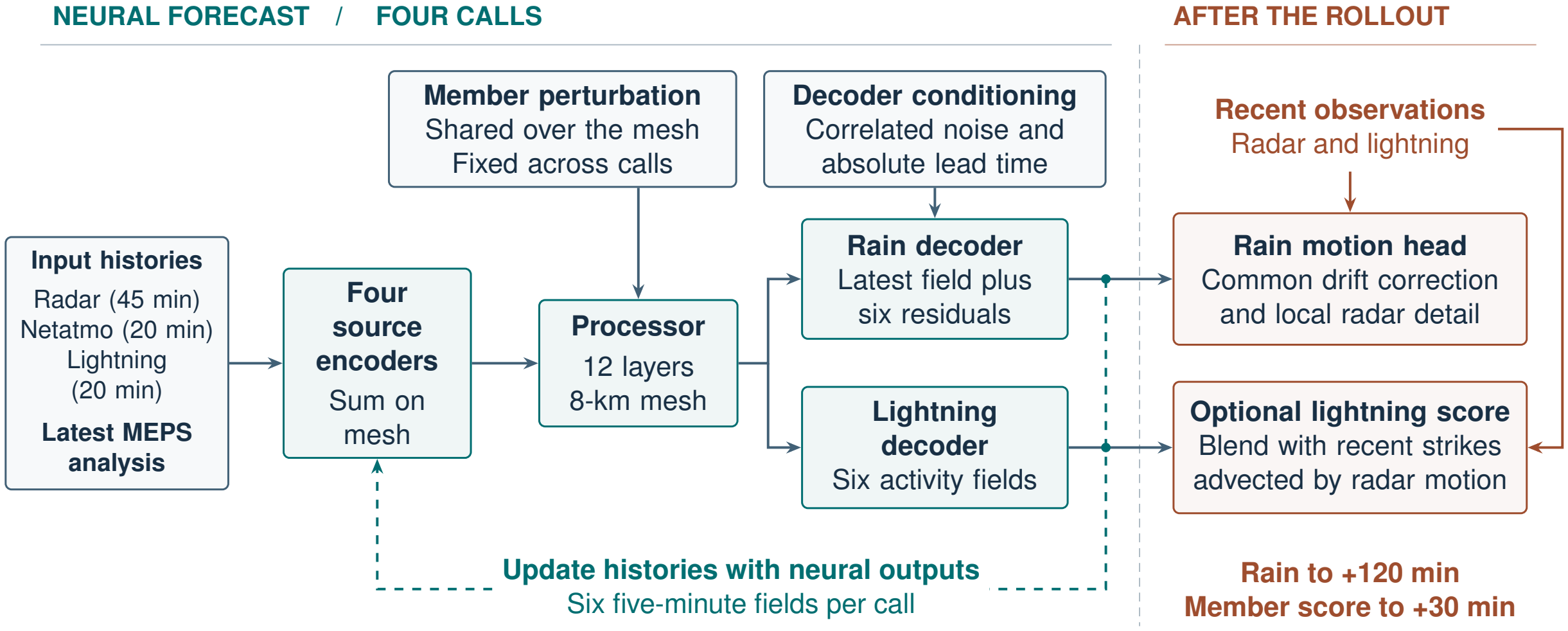

Separate decoders predict precipitation and lightning (Fig.~\ref{fig:architecture}). Both outputs update their input histories before the next call, giving each member its own evolving meteorological context. The latest radar field, initially observed and subsequently predicted, supplies a precipitation persistence reference. Precipitation targets come from the quality-controlled, Netatmo-adjusted radar archive described in Section~\ref{sec:postproc}.

\subsection{Quality-controlled, station-adjusted radar target}
\label{sec:postproc}

Nowsemble uses Netatmo-adjusted radar fields as precipitation targets, while raw radar and station observations enter the model through separate graph encoders. This archive comes from the precipitation processing used operationally by MET Norway for Yr. Citizen observations have supported operational forecast production at MET Norway since 2018 \citep{nipen2020adopting}, and Netatmo rain-gauge measurements were incorporated into Yr's radar-based precipitation nowcasts in 2021 \citep{velle2021yr}.

The density of this network comes with variable sensor quality, siting, and availability. MET Norway developed its automatic quality-control framework for such changing citizen networks. The precipitation checks combine physical plausibility tests with comparisons among neighbouring gauges and against the radar field; measurements from unheated gauges can also be rejected when temperatures indicate possible solid precipitation \citep{baserud2020titan,nipen2020adopting}. Radar masking, station quality control, and station adjustment have distinct roles. The radar mask removes pixels affected by unreliable measurements, station quality control rejects suspect gauges, and the accepted station observations adjust rain rates over the retained radar field.

\begin{figure}[!htbp]
\centering
\includegraphics[width=\textwidth]{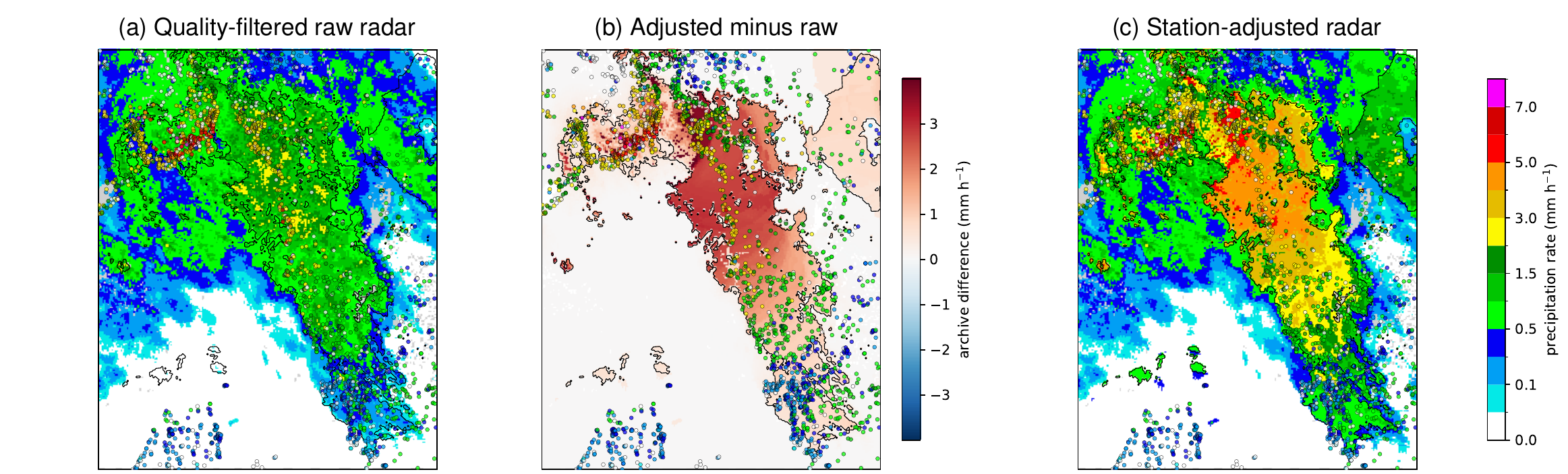}
\caption{Station-informed radar adjustment at 1510 UTC 24 November 2024. From left to right: quality-filtered raw radar, adjusted-minus-raw rain rate, and station-adjusted radar. All panels use common finite support after applying the raw-radar quality mask. Circles show physical-range-filtered Netatmo accumulations for the preceding hour ending at 1500 UTC, expressed as hourly mean rates; these have different temporal support from the instantaneous radar field. Black contours enclose absolute adjustments of at least 0.5~\mmh.}
\label{fig:radar_adjustment}
\end{figure}

The resulting archive provides spatially complete five-minute target fields at radar resolution whose intensities are constrained by measurements at the ground. The adjustment propagates station information beyond individual gauge locations while retaining the observed radar structure. Nowsemble learns to reproduce this corrected field from raw radar and Netatmo observations supplied on their own spatial supports. Figure~\ref{fig:radar_adjustment} illustrates the target processing at 1510 UTC 24 November 2024. The adjustment strengthens the central rain band over a connected area and makes smaller reductions elsewhere.

\subsection{Stochastic state carried by each member}
\label{sec:stoch}

We index the 24 forecast fields by $l=1,\ldots,24$. Field $l$ corresponds to a lead time of $5l$ minutes. Member $m$ receives a four-component processor-noise vector
\begin{equation}
 \mathbf q^{(m)}\sim\mathcal N(\mathbf0,0.2^2 I_4),
 \label{eq:q}
\end{equation}
where $I_d$ denotes the $d\times d$ identity matrix. Draws are independent across members. A learned projection combines this vector with the encoded features before the processor. We want the same meteorological inputs to produce different plausible scenarios, while keeping the stochastic forcing spatially coherent. Sampling noise independently at every hidden node, as in AIFS-CRPS \citep{lang2024aifscrps,miralles2026pointwise}, produced visible speckles in the 1-km output on our dense regional graph. We therefore draw one vector per member, broadcast it across all hidden nodes, and retain it through all four calls. Local features still translate the shared perturbation into spatially varying responses, allowing identical inputs to generate distinct but spatially coherent trajectories.

The precipitation decoder receives a second, eight-component noise state. We initialise $\mathbf z^{(m)}_1\sim\mathcal N(\mathbf0,\sigma^2I_8)$ and, for $l=2,\ldots,24$, use
\begin{equation}
 \mathbf z^{(m)}_l=\rho_5\mathbf z^{(m)}_{l-1}
 +\sigma\sqrt{1-\rho_5^2}\boldsymbol\epsilon^{(m)}_l,
 \label{eq:z}
\end{equation}
where $\boldsymbol\epsilon^{(m)}_l\sim\mathcal N(\mathbf0,I_8)$ are independent innovations and $\sigma^2=0.02$. We parameterise persistence over one 30-minute model call and set this correlation to 0.95. Six five-minute steps span a call, giving $\rho_5=0.95^{1/6}$. The correlation at a lag of $k$ steps is therefore $0.95^{k/6}$. The state continues across call boundaries instead of restarting there.

The same decoder is reused for each call. The absolute lead time distinguishes +5 from +35 minutes, for example, even though both occupy the first output position. We provide the six features $u$, $u^2$, $\sin(\pi u)$, $\cos(\pi u)$, $\sin(2\pi u)$, and $\cos(2\pi u)$, where $u=l/24$. A small multilayer perceptron maps the noise state and these six features to scales and shifts of local decoder features. The resulting learned corrections are centred over the six outputs of each call, then added to the base prediction and latest radar reference before output bounding.

Correlation controls how smoothly the latent perturbation evolves. Conditioning on lead time lets the decoder learn how strongly to respond to that perturbation as the forecast progresses. The factor $\sqrt{1-\rho_5^2}$ preserves the noise variance at $\sigma^2$; increasing forecast spread comes from the learned response and diverging member histories, rather than an imposed increase in noise amplitude.

\begin{figure}[!htbp]
\centering
\includegraphics[width=\textwidth]{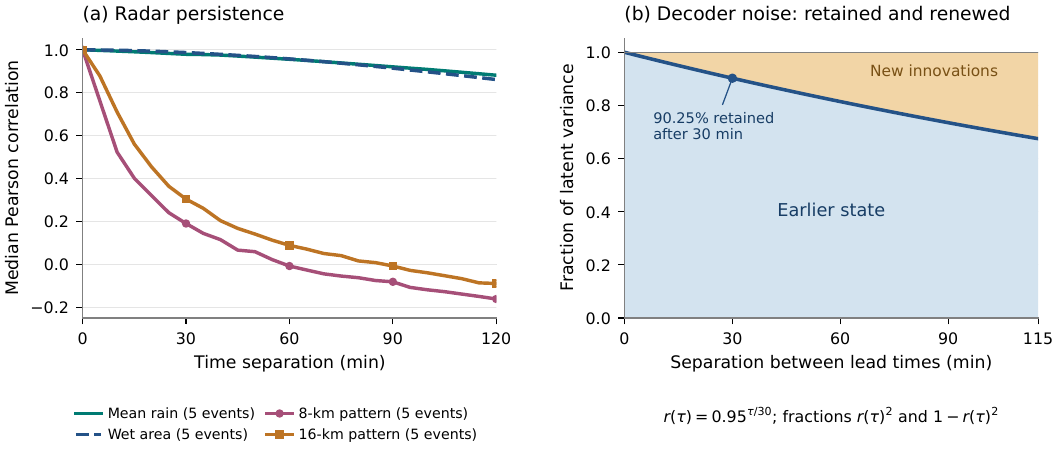}
\caption{Observed persistence and the decoder-noise design. (a) Median Pearson correlations for domain-mean rainfall and wet-area fraction across five events in January, November and December 2024, and for fixed-grid rain patterns at 8- and 16-km support within the same events. Pattern correlations include precipitation motion. (b) Fractions of Gaussian-state variance inherited from the earlier state, $r(\tau)^2$, and supplied by subsequent innovations, $1-r(\tau)^2$, where $r(\tau)=0.95^{\tau/30}$ and $\tau$ is the separation in minutes. Total latent variance remains constant before learned conditioning.}
\label{fig:noise_motivation}
\end{figure}

We choose a highly persistent decoder state so that each member retains a consistent perturbation through successive forecast calls, while innovations gradually modify its evolution. The decoder combines this state with changing meteorological features and absolute lead time, allowing precipitation patterns to move and decorrelate faster than the stochastic state. As a diagnostic, we compare the persistence of the decoder noise with that of observed rainfall at several spatial scales across five radar events (Fig.~\ref{fig:noise_motivation}). The latent correlation does not estimate the lifetime of individual rain cells.

\subsection{Training across forecast fields}

Nowsemble retains the precipitation losses used in \textit{Pointwise is Pointless?}: pointwise almost-fair kernel CRPS, spectral CRPS, rolling-accumulation, and wet-area terms \citep{miralles2026pointwise,lang2024aifscrps}. These terms constrain local probabilistic skill, spatial structure, accumulated rainfall, and precipitation extent. We add a temporal increment loss to match observed five-minute changes and to constrain transitions across the 30-minute autoregressive blocks. Let $p^{(m)}_{l,i}=\widehat R^{(m)}_{l,i}/s_R$ and $y_{l,i}=R_{l,i}/s_R$ denote predicted and observed rain rates at radar node $i$, divided by the training standard deviation $s_R\approx0.3$~\mmh. For each consecutive forecast pair, the increment error is
\begin{equation}
 e^{(m)}_{l,i}=\bigl(p^{(m)}_{l,i}-p^{(m)}_{l-1,i}\bigr)
              -\bigl(y_{l,i}-y_{l-1,i}\bigr).
 \label{eq:increment_error}
\end{equation}
We apply the Huber function
\begin{equation}
 H_\delta(e)=
 \begin{cases}
 \tfrac12e^2, & |e|\leq\delta,\\
 \delta\bigl(|e|-\tfrac12\delta\bigr), & |e|>\delta,
 \end{cases}
 \qquad
 L_{\mathrm{time}}=\lambda\,\mathcal R_w\!\left[H_\delta(e)\right],
 \label{eq:increments}
\end{equation}
with $\delta=0.3$ and $\lambda=3$. Here $\mathcal R_w$ applies normalised radar-node and variable weights, omits missing targets, averages over batch and member dimensions, and reduces over grid and time. The Huber function penalises small increment errors quadratically and large errors linearly.

Matching observed changes allows movement, growth, and decay while penalising unsupported jumps. Previous predictions and targets are retained across calls, so the +30/+35, +60/+65, and +90/+95-minute pairs receive the same treatment as other consecutive fields. Gradients pass through the preceding predictions.

The precipitation objective combines the four losses retained from \textit{Pointwise is Pointless?} with the temporal increment loss in Eq.~\ref{eq:increments}. We refer to the latter as the boundary loss because it includes pairs of fields from successive calls, although we evaluate it for every pair of consecutive lead times.

The lightning encoder ingests five observed strike-count fields, and the separate decoder predicts lightning occurrence for the next six five-minute steps. A grid cell is active if it records at least one strike in a five-minute interval. After precipitation training, five short adaptation epochs update only this decoder while all encoders, the processor, and the precipitation decoder remain frozen. The lightning objective combines binary cross-entropy (BCE) for occurrence in each five-minute interval and over the full 30-minute block with a differentiable ensemble critical success index (soft CSI) for the block. Predicted lightning updates the input history for subsequent calls.

\subsection{Motion correction}
\label{sec:operations}

\paragraph{Precipitation.}
The GNN learns how rain areas move, grow and decay. Even a small error in the speed or direction of a rain band can displace it substantially over two hours. The precipitation head corrects this drift by applying the same translation and rotation to all members at a given lead time. We estimate the difference between observed and predicted motion from two sequences that share the last observed radar field. The first contains the four radar fields from $-15$ to 0 minutes. The second starts at 0 and continues with member~0 at $+5$, $+10$ and $+15$ minutes. For each consecutive pair we estimate optical flow \citep{farneback2003} on spatially pooled, smoothed log-transformed rain rates. We take local medians of the flow in rainy areas with sufficient spatial contrast and interpolate these estimates over the domain.

Let $\mathbf v_{\mathrm{obs}}$ and $\mathbf v_{0}$ denote the componentwise median displacements per five-minute step over the three observed and three forecast intervals, respectively. We fit their difference over valid rainy pixels by least squares using
\begin{equation}
  \mathbf v_{\mathrm{obs}}(\mathbf x)-\mathbf v_0(\mathbf x)
  \simeq \mathbf b + \omega
  \begin{pmatrix}-(y-y_c)\\x-x_c\end{pmatrix},
  \label{eq:drift}
\end{equation}
where $\mathbf x=(x,y)$ denotes position in native grid cells, $(x_c,y_c)$ is the centroid of the fitting region, $\mathbf b$ is the translation per step and $\omega$ is the angular velocity. We integrate this rigid motion up to each lead time and remap the precipitation fields accordingly. Using a single reference member also means that an error specific to that member can affect the adjustment of the entire ensemble.

Two local operations accompany the drift correction. Before remapping, we apply a median filter near boundaries where the pair of hidden nodes connected to a radar pixel changes, then rescale the filtered field to restore its original sum when the filtered sum is positive. To retain detail in weak rain, we transport the last observed radar field along each member's own estimated motion and blend it with the displaced forecast. The weight of the radar contribution decreases smoothly to zero as the forecast rain rate increases. The precipitation head runs on the CPU after all four model calls. Its parameters are fixed at inference and do not enter the training loss. The archived forecasts do not allow us to isolate the effect of this correction on forecast skill.

\paragraph{Lightning.}
For the first 30 minutes, an optional lightning head blends each member's predicted activity with recent observations advected using radar motion. We rescale the lightning decoder output and apply a sigmoid function before blending on an 8-km grid. We average radar motion estimates over the preceding 15 and 30 minutes, advect the five observed occurrence masks to the issue time and then advance the combined activity in five-minute steps. The contribution of each observation decays with its age and with lead time. The result is an uncalibrated score for each member and five-minute interval through $+30$ minutes. For Fig.~\ref{fig:operationalflash}, we average the scores of two members at each native grid point and then over valid points in each 8-km cell. In this example, a mean score of at least 0.045 indicates a forecast of lightning in that five-minute interval.

\subsection{Lightning probabilities}
\label{sec:lightprob}

We estimate the probability of at least one strike in an 8-km cell from the lightning decoder output before motion correction. For member $m$ at a lead time of $5l$ minutes, let $p_{ml}$ be the mean of $\operatorname{sigmoid}(d/s)$ over the native nodes of the cell, where $d$ is the decoder output and $s=0.009829$. For a single five-minute interval we average $p_{ml}$ over the ten members. For the optional map of lightning during the first half-hour, we combine the six intervals within each member using the noisy-OR rule, which treats them as independent. We then average over members and apply the same prior correction as for a single interval. For the half-hour map this gives
\begin{equation}
 A=\frac{1}{10}\sum_{m=0}^{9}\left[1-\prod_{l=1}^{6}(1-p_{ml})\right], \qquad
 P=\frac{\pi A}{\pi A+(1-\pi)(1-A)},
 \label{eq:lightprob}
\end{equation}
where $\pi=2.775\times10^{-5}$ is the event prior. We retain all probabilities at five-minute intervals from 0 to +120 minutes. For the half-hour map we display cells with $P\geq0.87$, with further category boundaries at 0.95 and 0.99. We chose 0.87 by maximising the CSI for this window over two events. This threshold does not apply to individual lead times or to the motion-adjusted scores in Fig.~\ref{fig:operationalflash}.

\section{Verification}
\label{sec:verif}
We train Nowsemble on data from 2020 up to September 2024. We monitor the loss on the validation set for September and October 2024 and use the remaining data from November 2024 onwards for testing.

We compare ten Nowsemble members with the operational radar-advection benchmark for 79 initialisations across four events. Instantaneous scores use grid points where both adjusted radar and advection are finite and end at +115 minutes because the advection archive has no +120 field.

Figures~\ref{fig:fss} and~\ref{fig:spread} use forecasts from a research configuration of Nowsemble and include 12 additional initialisations on 1 January 2024. We used all 91 cases during model development. The fractions skill score (FSS; \citealp{roberts2008scale}) measures precipitation coverage at neighbourhood scales. We report FSS at thresholds of 0.1, 0.5 and 1~\mmh\ within square windows of 5, 15 and 25 radar cells per side. We score each member separately and average first over initialisations and then over members. We assess ensemble spread and the error of the ensemble mean separately.

The evolution figure follows fixed member identities throughout the two-hour forecast. The local examples show wet and dry areas for which a station and the surrounding adjusted radar agree, while advection predicts the opposite state. They illustrate how the model changes a forecast locally. The FSS provides the broader comparison with advection.

\section{Results}
\label{sec:results}
\subsection{Different evolutions of the same rain system}

\begin{figure}[!htbp]
\centering
\includegraphics[width=\textwidth,height=0.77\textheight,keepaspectratio]{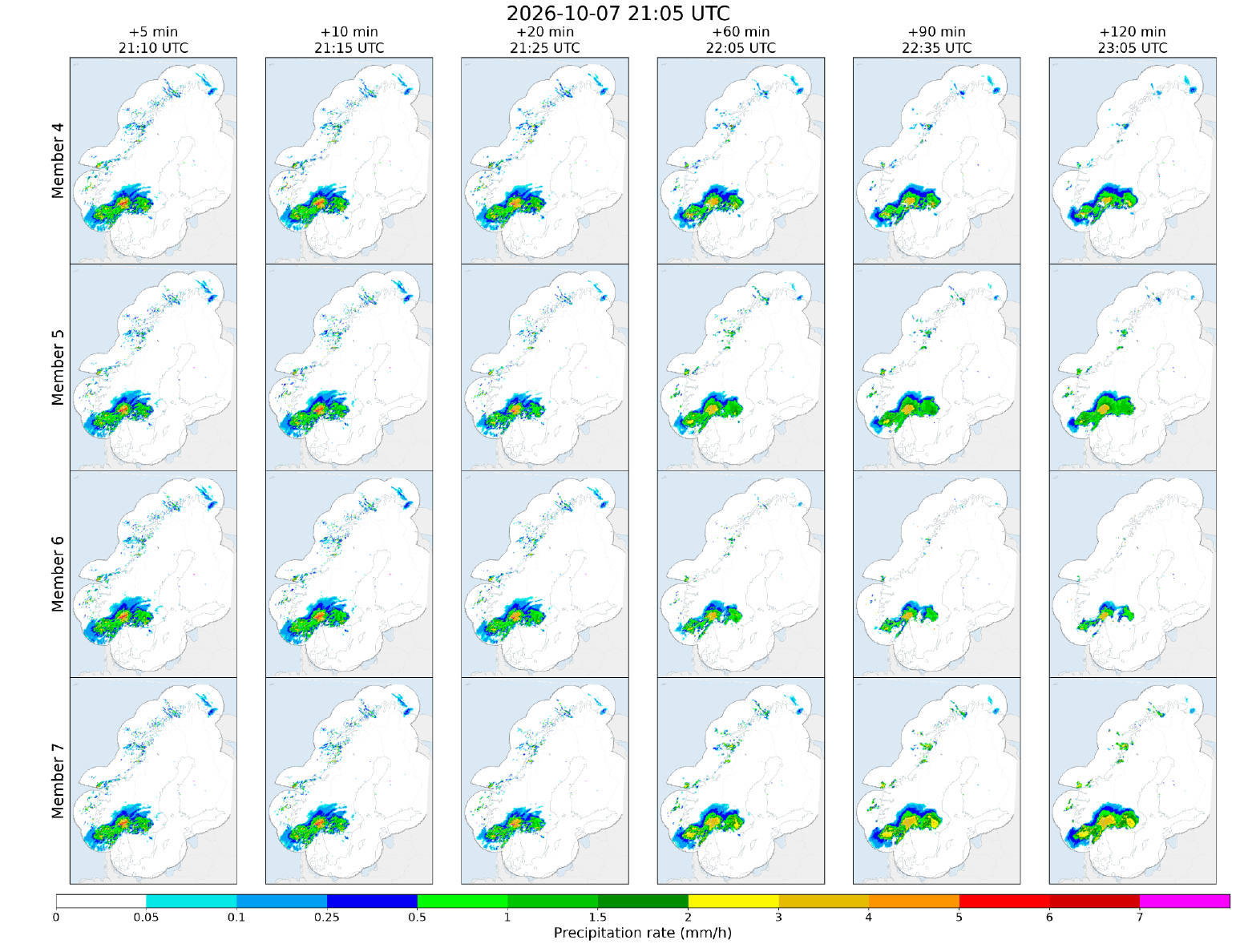}
\caption{Precipitation members initialised at 2105 UTC 7 October 2026. Rows show members 4--7; columns show +5, +10, +20, +60, +90, and +120 minutes, with valid times above each column. Similar initial rain structures develop different extents and local intensities over southern Norway. Colours show rain rate in \mmh\ on a common scale. The same member occupies each row throughout the sequence.}
\label{fig:evolution}
\end{figure}

Figure~\ref{fig:evolution} follows four members initialised at 2105 UTC 7 October 2026. At +5, +10, and +20 minutes, they contain similar rain areas over southern Norway and a weaker band farther north. Their later evolution separates. Members 4 and 7 retain an elongated southern system with several local maxima. Member 6 develops a smaller rain area and weakens more of the northern precipitation. Member 5 retains substantial southern rain, with a different outline and distribution of intensity between its lobes.

At +90 and +120 minutes, every displayed member still contains concentrated southern rain areas. Their extent and internal organisation differ: some members retain a broader system, while another confines rain to a smaller area. Each row can be followed through the two-hour forecast.

We observe no abrupt jumps between autoregressive forecast blocks in the inspected five-minute sequences.

\subsection{Wet and dry areas missed by advection}

\begin{figure}[!htbp]
\centering
\includegraphics[width=\textwidth]{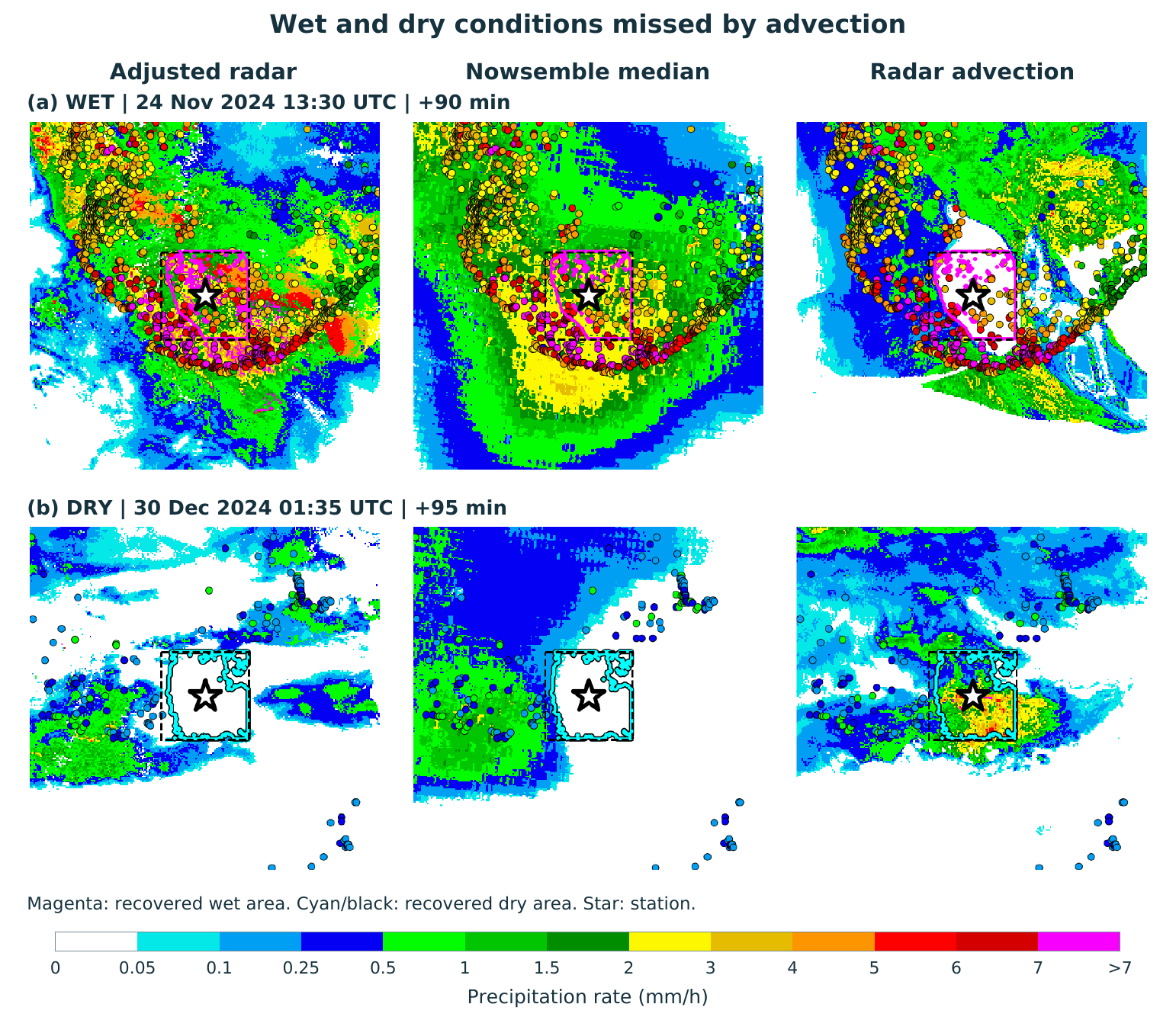}
\caption{Selected wet and dry conditions captured by Nowsemble where radar advection fails. Columns show adjusted radar, the Nowsemble median, and advection. (a) At +90 minutes on 24 November, Nowsemble retains rain over a wet station and surrounding observed rain area, where advection is dry. (b) At +95 minutes on 30 December, Nowsemble preserves a dry gap where advection predicts rain. Stars mark the selected stations; coloured circles show station observations and dashed boxes the scoring windows. Magenta outlines corrected wet areas; cyan with a black outline marks corrected dry areas.}
\label{fig:cases}
\end{figure}

In the wet case, valid at 1330 UTC 24 November 2024, advection places a large dry area around the selected station (Fig.~\ref{fig:cases}a). The station is wet, and radar shows precipitation extending well beyond it. Nowsemble retains rain throughout much of that area. Its median captures the local wet state and surrounding coverage, while the magenta outline identifies rain missed by advection. Nowsemble underestimates some local maxima, but avoids the occurrence error over a connected area around the station.

The dry case, valid at 0135 UTC 30 December, shows the converse (Fig.~\ref{fig:cases}b). The station is dry and radar shows a gap within surrounding precipitation. Advection puts rain across the station and much of the scoring box. Nowsemble retains a dry area there and precipitation to the side. The cyan outline marks this corrected dry region. Together, the examples show that the model can recover rain missed by advection and remove a false wet signal, depending on the local situation.

These corrections extend beyond the selected points to the neighbouring radar field, addressing the support question raised in \textit{Pointwise is Pointless?}.

\subsection{Member skill and ensemble separation}

\begin{figure}[!htbp]
\centering
\includegraphics[width=\textwidth,height=0.615\textheight,keepaspectratio]{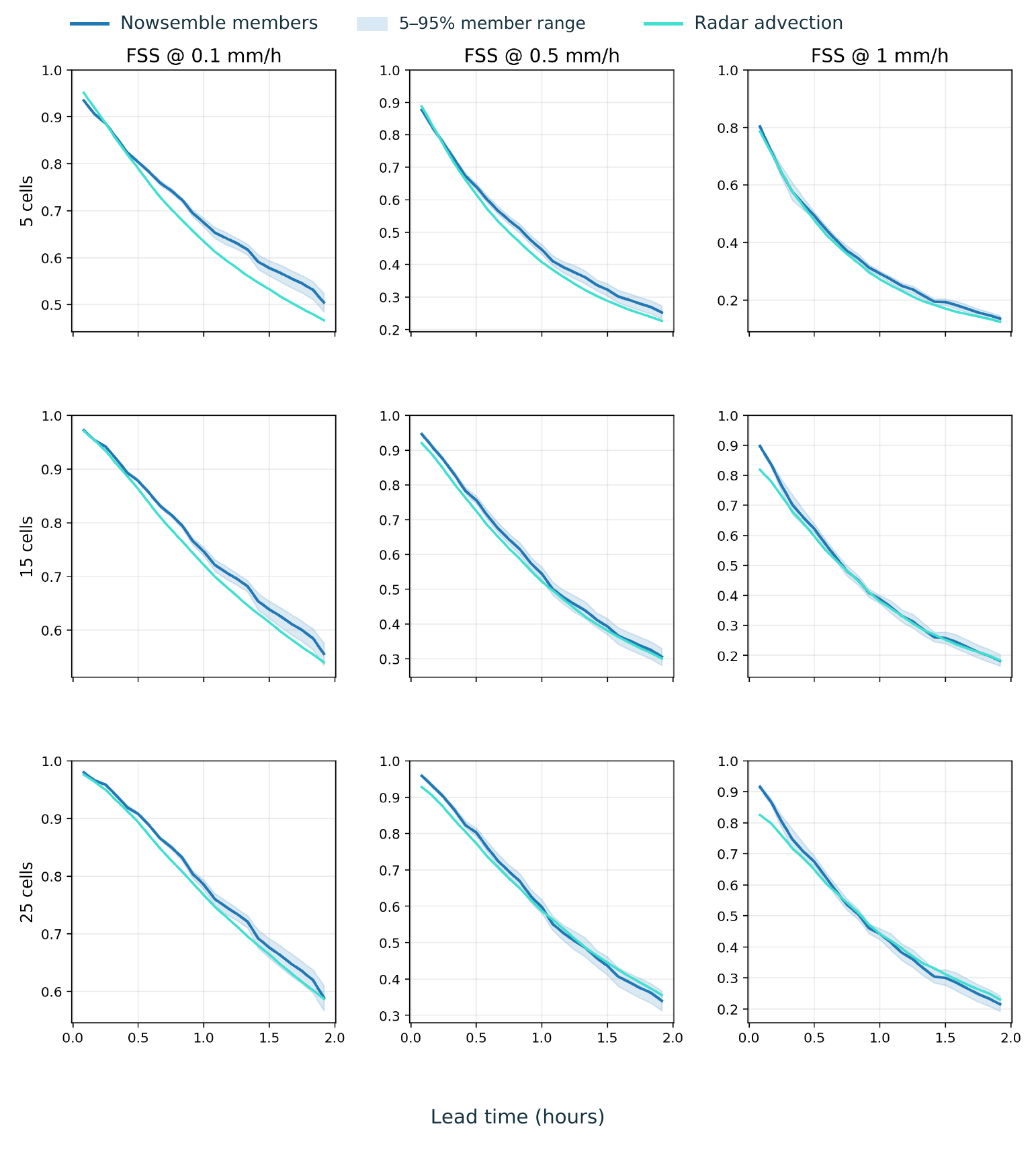}
\caption{Fractions skill score by lead time for Nowsemble (blue) and radar advection (turquoise). The blue line and shading show the mean and the 5th to 95th percentile range across the ten member curves. Columns give rain-rate thresholds and rows give the side length of the square neighbourhood. Vertical scales differ between panels.}
\label{fig:fss}
\end{figure}

At $+30$~minutes, the mean FSS of individual Nowsemble members exceeds that of radar advection at all three thresholds and neighbourhood sizes (Fig.~\ref{fig:fss}). At 0.1~\mmh, the advantage persists into the second hour and is clearest in the smallest neighbourhood. At 0.5 and 1~\mmh, the difference depends on spatial scale. By $+115$~minutes, Nowsemble still has higher FSS in the $5\times5$-cell neighbourhood, whereas advection has a slight advantage in the $25\times25$-cell neighbourhood.

\begin{figure}[!htbp]
\centering
\includegraphics[width=\textwidth]{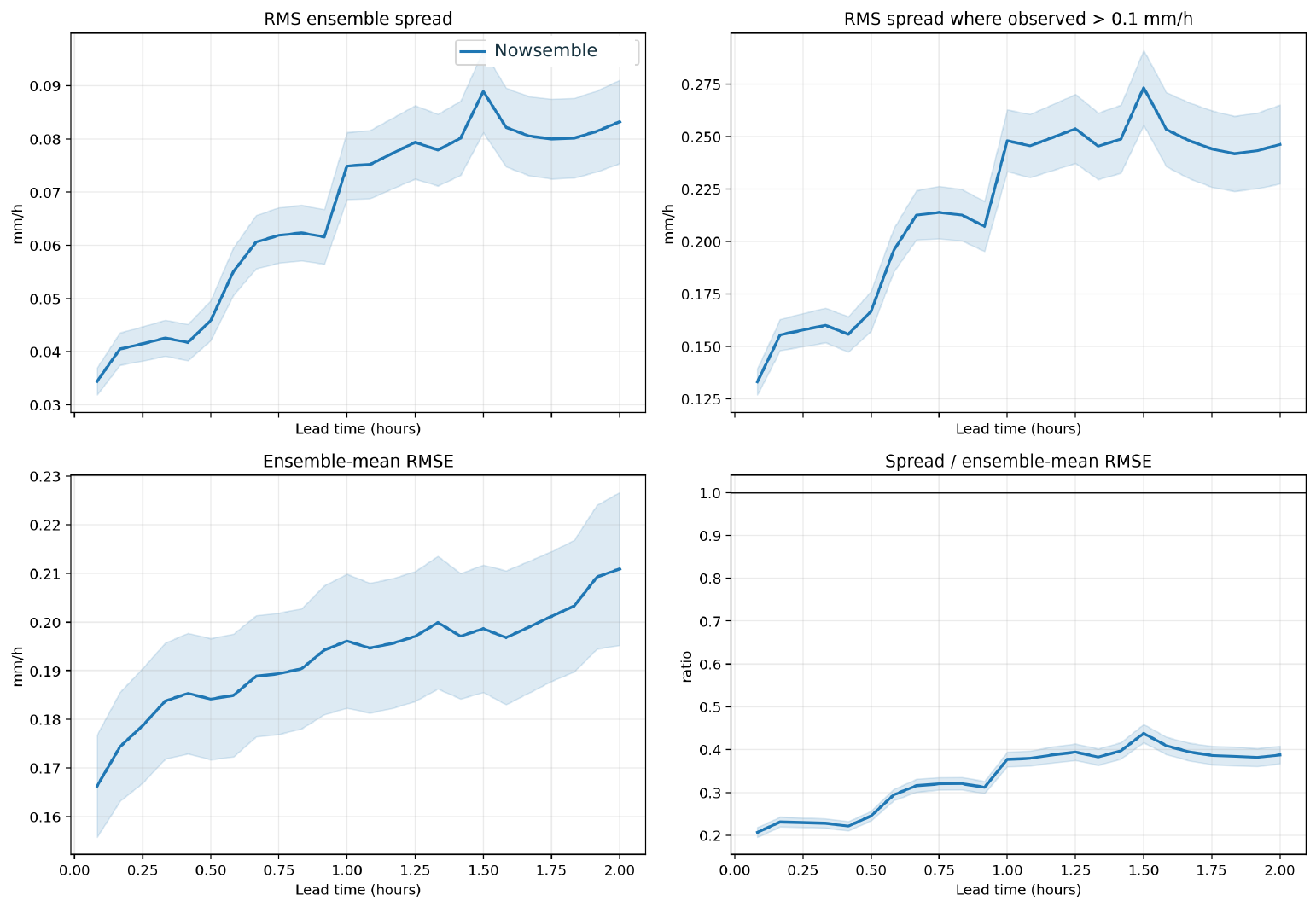}
\caption{RMS ensemble spread over the full domain and observed-wet pixels, ensemble-mean RMSE, and their per-start ratio. Shading gives the mean plus or minus 1.96 standard errors across starts. Spread generally increases with lead time but remains below error.}
\label{fig:spread}
\end{figure}

Ensemble spread generally increases with lead time but remains below the error of the ensemble mean, indicating underdispersion (Fig.~\ref{fig:spread}).

\clearpage
\subsection{Precipitation over southern Sweden and coastal Norway}
\label{sec:operationalexamples}

\begin{figure}[!htbp]
\centering
\includegraphics[width=0.95\linewidth]{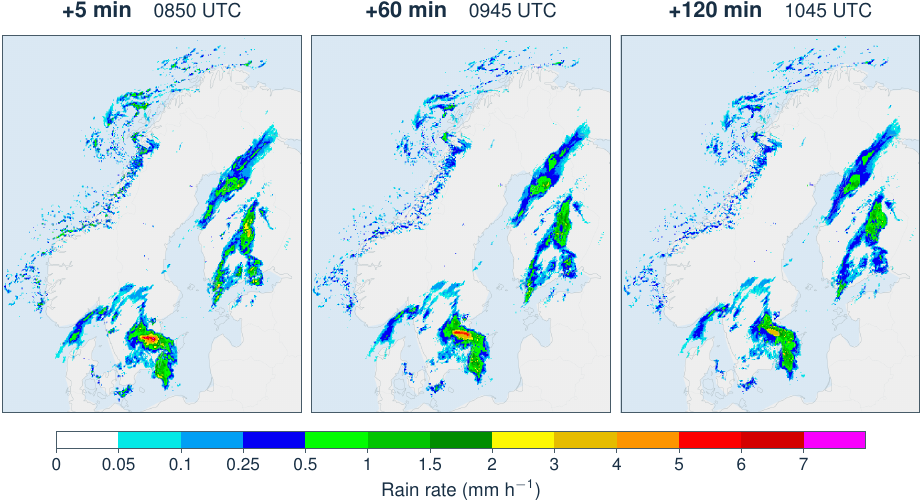}
\caption{Rain rate in member~0 of the Nowsemble forecast initialised at 0845~UTC on 16 November 2026. The three panels follow the same member at $+5$, $+60$ and $+120$~minutes.}
\label{fig:operationalmember}
\end{figure}

At 0850~UTC on 16 November 2026, five minutes into the forecast, member~0 places a compact rain maximum over southern Sweden (Fig.~\ref{fig:operationalmember}). The maximum weakens during the forecast. Farther north, two rain bands remain distinct over Finland and the Gulf of Bothnia.

\begin{figure}[!htbp]
\centering
\includegraphics[width=0.92\linewidth]{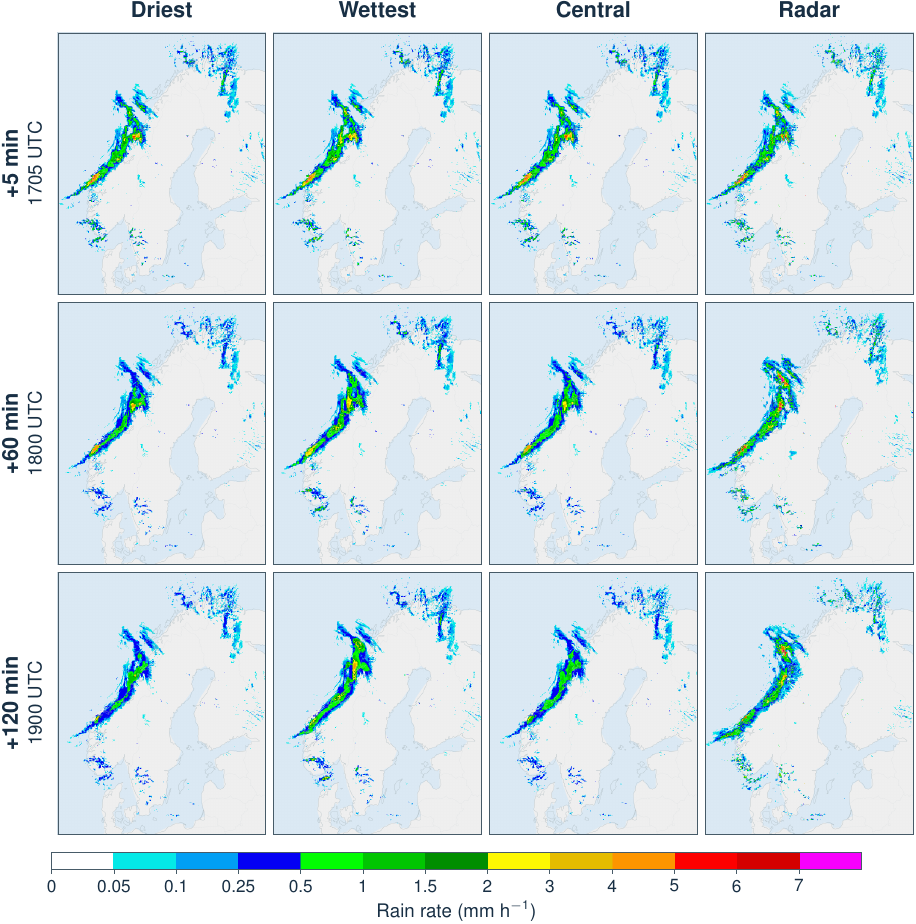}
\caption{Nowsemble and radar rain rates for the forecast initialised at 1700~UTC on 14 November 2026. Each row compares the driest, wettest and central forecast fields with radar at the same valid time. All panels use the same rain-rate scale.}
\label{fig:operationalensemble}
\end{figure}

In the 1700~UTC cycle on 14 November 2026, the driest, wettest and central forecasts place a narrow rain band along the Norwegian coast at $+5$~minutes (Fig.~\ref{fig:operationalensemble}). By $+120$~minutes, all three retain the curvature of the band seen in radar. They differ most near its northern end, where the wettest forecast maintains a broader area of heavy precipitation.

\FloatBarrier
\subsection{Five-minute lightning guidance}
\label{sec:lightning}

\begin{figure}[!htbp]
\centering
\includegraphics[width=0.97\linewidth]{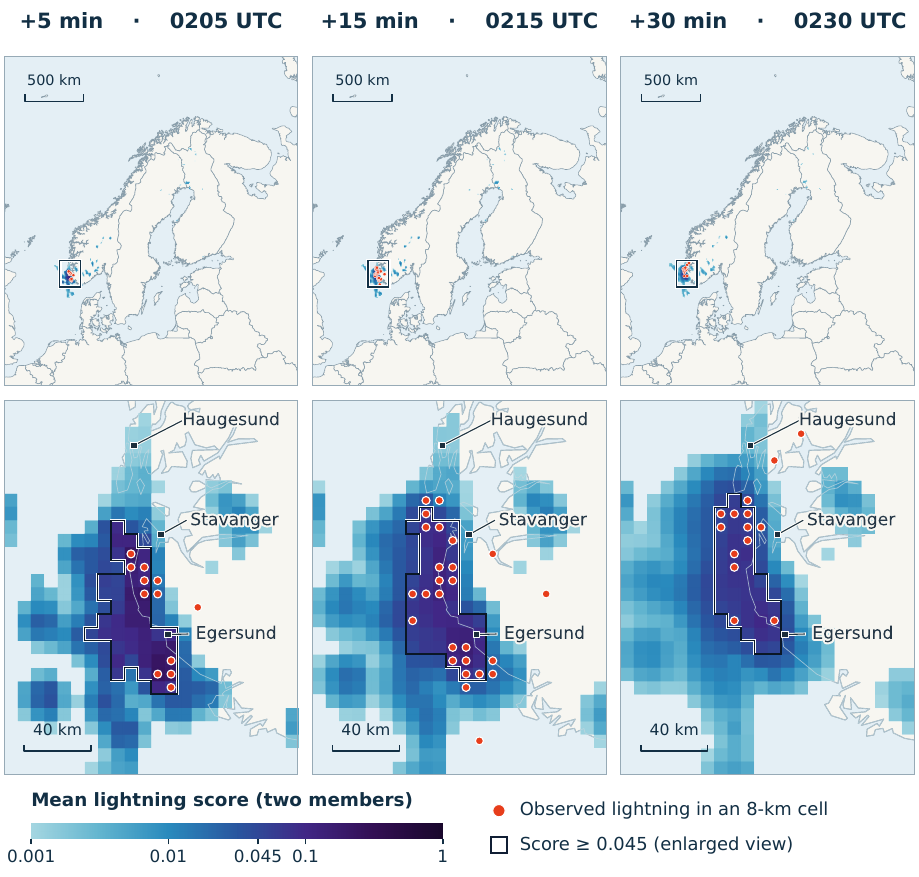}
\caption{Lightning forecast initialised at 0200~UTC on 10 September 2025. The lower panels enlarge the boxed areas in the top row. Each red dot marks an 8-km cell with at least one strike in the preceding five minutes. Colours show the mean motion-adjusted score of two members on a log scale. We omit scores below 0.001 for clarity and outline cells with scores of at least 0.045.}
\label{fig:operationalflash}
\end{figure}

Between 0205 and 0230~UTC on 10 September 2025, the main area of lightning activity moves north along the Norwegian coast from near Egersund to just west of Stavanger (Fig.~\ref{fig:operationalflash}). Nowsemble captures this shift but misses the northernmost strikes near Haugesund. A full verification of lightning nowcasting is outside the scope of this study.

\FloatBarrier
\section{Forecast production at MET Norway}
\label{sec:production}

\begin{figure}[!htbp]
\centering
\resizebox{\linewidth}{!}{% Adapted from the 1030 UTC example in the MET Norway presentation for Yr.
\begingroup
\definecolor{opink}{HTML}{19384A}
\definecolor{opteal}{HTML}{006F75}
\definecolor{opgray}{HTML}{617785}
\definecolor{opgrid}{HTML}{CDDBE0}
\definecolor{oprust}{HTML}{A44021}
\begin{tikzpicture}[x=1pt,y=1pt,text=opink,font=\sffamily\fontsize{10}{11.7}\selectfont,
   every node/.style={inner sep=0pt},row/.style={anchor=west,font=\sffamily\bfseries\fontsize{10.5}{12}\selectfont},
   tinylabel/.style={font=\sffamily\fontsize{9}{11}\selectfont},
   taken/.style={circle,fill=opteal,draw=opteal,minimum size=7pt,line width=.8pt},
   spare/.style={circle,fill=white,draw=opgray,minimum size=7pt,line width=1pt}]
\node[row] at (0,0) {Time (UTC)};
\foreach \i/\tim in {0/0930,1/0935,2/0940,3/0945,4/0950,5/0955,6/1000,7/1005,8/1010,9/1015,10/1020,11/1025,12/1030} {
 \draw[opgrid,line width=.43pt] (92+30*\i,-10)--(92+30*\i,-79);
 \node[tinylabel] at (92+30*\i,0) {\tim};}
\foreach \pos/\name in {-20/Radar,-43/Netatmo,-67/Lightning}{
 \node[row] at (0,\pos) {\name};}
\draw[opgrid,line width=.8pt] (182,-20)--(452,-20);
\draw[opgrid,line width=.8pt] (332,-43)--(452,-43);
\draw[opgrid,line width=.8pt] (92,-67)--(452,-67);
\foreach \i in {3,...,12} \node[taken] at (92+30*\i,-20) {};
\foreach \i in {0,...,7} \node[spare] at (92+30*\i,-67) {};
\foreach \i in {8,...,12} \node[taken] at (92+30*\i,-67) {};
\foreach \i in {8,9,11,12} \node[taken] at (92+30*\i,-43) {};
\fill[white] (392,-43) circle (5pt);
\draw[oprust,line width=1.9pt,line cap=round] (388.8,-46.2)--(395.2,-39.8) (388.8,-39.8)--(395.2,-46.2);
\draw[oprust,line width=1pt,-{Stealth[length=4pt,width=4pt]}] (362,-48.5) ..controls(362,-61)and(392,-61).. (392,-49);
\node[anchor=west,text=oprust,fill=white,inner sep=2.4pt] at (89.6,-43) {Use the 1015 file for the missing 1020 file};
\draw[opgrid,line width=.6pt] (0,-82)--(463,-82);
\node[row] at (0,-98) {MEPS};
\node[spare] at (92,-98) {};
\node[anchor=west] at (101,-98) {0800};
\node[taken] at (144,-98) {};
\node[anchor=west] at (153,-98) {0900};
\node[anchor=west] at (202,-98) {Latest analysis at or before 0930 UTC};
\draw[opgrid,line width=.6pt] (0,-114)--(463,-114);
\node[taken] at (4,-127) {};
\node[anchor=west] at (14,-127) {Used by the model};
\node[spare] at (151,-127) {};
\node[anchor=west] at (161,-127) {Prepared but unused};
\draw[oprust,line width=1.9pt,line cap=round] (318,-130.2)--(324.4,-123.8) (318,-123.8)--(324.4,-130.2);
\node[anchor=west] at (332,-127) {Missing station file};
\end{tikzpicture}
\endgroup}
\caption{Inputs for a 1030~UTC forecast. The model uses ten radar fields, five Netatmo fields and the last five of the thirteen lightning fields prepared for the hour. The 1015~UTC Netatmo file supplies two consecutive inputs. The input window starts at 0930~UTC, so we use the 0900~UTC MEPS analysis.}
\label{fig:inputtimes}
\end{figure}
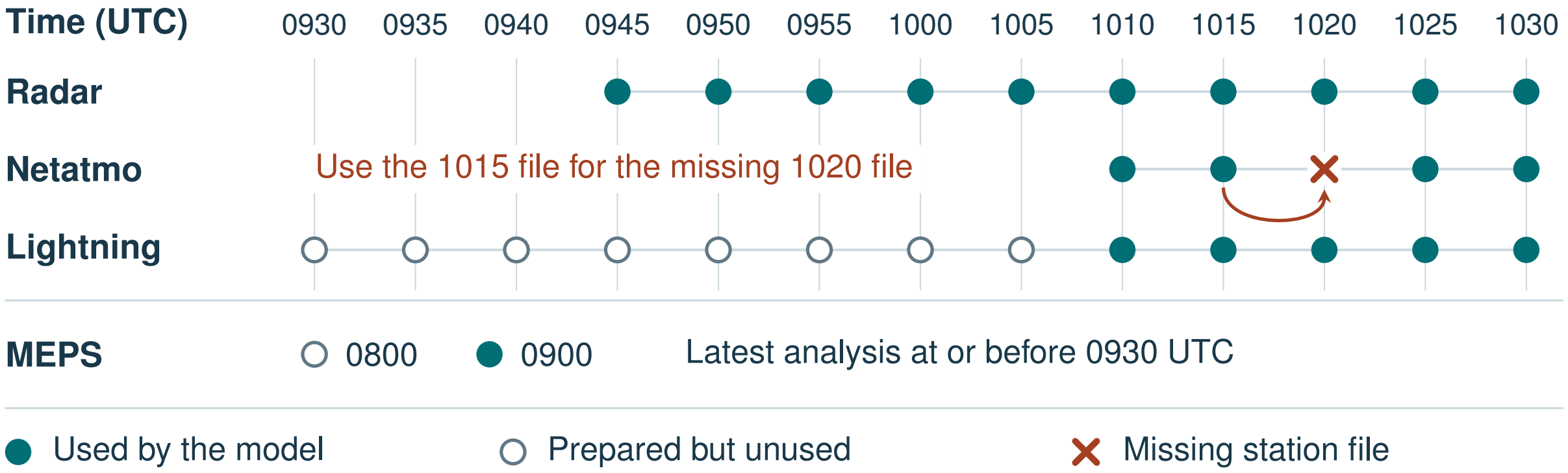

At MET Norway we run Nowsemble pre-operationally in a container. A radar composite arriving on the quarter hour triggers a forecast. We initialise it from the latest five-minute composite available when the job starts, without waiting for the station adjustment (Fig.~\ref{fig:inputtimes}).

We retrieve and process the four inputs in parallel. We read radar composites, Netatmo reports and the latest available MEPS analysis from MET Norway's production archive. The same processing would apply if we used the latest MEPS forecast for that valid time instead. We fetch lightning detections through Frost and count strikes in five-minute intervals. Each task uses \texttt{anemoi-datasets} to build its own Zarr dataset, so preparation takes roughly as long as the slowest task. Once the inputs are ready, we run the ten members sequentially on one NVIDIA H200 GPU. Producing the two-hour ensemble takes about two minutes.

If a Netatmo file is missing, we use the most recent file available within the preceding 15 minutes. We replace individual missing station and MEPS values with the training mean for the corresponding variable. We set missing pixels in an available radar composite to zero rain.

The run stops if a whole radar composite is missing or the lightning feed fails. A zero lightning count requires a valid observation interval with no detected strikes. For short radar outages, we are considering filling gaps in the ten-field history with predictions from the preceding nowcast at the corresponding valid times.

\FloatBarrier
\section{Discussion and conclusions}
\label{sec:discussion}

Nowsemble produces five-minute precipitation members with a multimodal GNN by retaining a processor draw, evolving a correlated decoder state, and conditioning on absolute lead time. The increment loss connects successive forecast blocks while allowing observed movement, growth, and decay. The displayed members retain organised rain areas over two hours and develop distinct local extents and intensities. Wet and dry cases show corrections extending around the selected stations. For light rain, Nowsemble retains an advantage over advection into the second hour across all three neighbourhood sizes. At higher thresholds, the advantage persists longest in the smallest neighbourhood.

Recent generative systems use shared stochastic conditioning to produce structured weather samples \citep{Alet2025,Weyn2026}. Nowsemble carries stochastic state through repeated calls at radar cadence, addressing the kind of sample artifacts reported in WeatherNext 3 \citep{Rasp2026}. The processor draw gives the member a persistent perturbation, while the decoder state lets member differences evolve with lead time. This construction preserves the native supports of the observation sources within the encoder--processor--decoder architecture. Further development could target underdispersion, particularly for intense precipitation.

\acknowledgments
We acknowledge the EuroHPC Joint Undertaking for awarding project EHPC-AIF-2026SC03-284 access to the LUMI-G computing resources through the EuroHPC AI Factory for Science and Collaborative EU Projects programme.

\datastatement
The implementation is available in the \texttt{nowcasting} branch of MET Norway's Anemoi Core fork (\url{https://github.com/metno/anemoi-core/tree/nowcasting}). The precipitation and lightning motion heads are available on the \texttt{nowcasting-lightning} branch (\url{https://github.com/metno/anemoi-core/tree/nowcasting-lightning}). The input datasets are listed in the Anemoi catalogue (\url{https://anemoi.ecmwf.int/}), together with source references and access information.

\setstretch{1.05}
\bibliographystyle{ametsocV6}
\bibliography{bibli}
\end{document}